\documentclass[conference]{IEEEtran}
\IEEEoverridecommandlockouts

\usepackage{cite}
\usepackage{amsmath,amssymb,amsfonts}
\usepackage{algorithmic}
\usepackage{graphicx}
\usepackage{textcomp}
\usepackage{xcolor}
\usepackage{booktabs}
\usepackage{multirow}
\usepackage{pgfplots}
\usepackage{hyperref}
\usepackage{microtype}
\pgfplotsset{compat=1.18}

\title{Interpretable Speaker Verification via a Structured Speaker World Model}

\author{\IEEEauthorblockN{Yang Liu, Florian Pinel, Li Wan, Ming Sun, Ankur Bansal, Surya Appini,\\
Yiteng Huang, Yong Xu, Yangyang Shi, Saurabh Adya, Florian Metze, Ahmed Aly}
\IEEEauthorblockA{Meta, USA \\
{\small\texttt{\{yangliuai, fpinel, wwanli, sunming425, anbansal, asurya, }} \\
{\small\texttt{yah, yongxu, yyshi, sadya, fmetze, ahhegazy\}@meta.com}}}}

\begin{document}
\maketitle

\begin{abstract}
Speaker verification (SV) typically compresses an utterance into a discriminative embedding, providing limited access to the speech factors and temporal structure underlying the representation. We instead formulate SV through a structured speaker world model, where frozen self-supervised speech observations are mapped to speaker-, content-, and environment-oriented latent states whose temporal evolution is explicitly predicted. To promote factor selectivity without directly supervising latent semantics, we introduce a controlled-pair objective that varies speaker, linguistic content, or acoustic condition while holding the other factors fixed. A layer-wise analysis of WavLM-large first reveals substantial variation in speaker discriminability, with layer~2 yielding 4.04\% EER compared with 13.50\% at the final layer. Post-hoc probes show particularly strong speaker separation: the speaker state achieves 99.9\% speaker-probe accuracy with nearly zero probe-accessible phonetic and environment information, while content and environment remain partially entangled. Controlled-pair regularization reduces LibriSpeech EER from 1.18\% to 0.55\%. Moreover, the learned speaker-state prediction residual transfers to zero-shot speaker change detection (SCD), achieving 0.451 F1 on the AMI test set with a 0.5\,s collar, compared with 0.340 for a matched embedding-based signal. These results show that structured predictive modeling with controlled factor variation can expose differentiated latent structure, improve speaker verification, and provide reusable speaker dynamics.
\end{abstract}


\section{Introduction}
\label{sec:introduction}

Speaker verification (SV) determines whether two utterances originate from the same speaker~\cite{bai2021speaker}. The field has progressed from i-vectors~\cite{dehak2011front} and x-vectors~\cite{snyder2018xvectors} to ECAPA-TDNN~\cite{desplanques2020ecapa}, MFA-Conformer~\cite{zhang2022mfa}, CAM++\cite{wang2023cam}, and ReDimNet2\cite{redimnet2}. Self-supervised learning (SSL) models such as WavLM~\cite{chen2022wavlm} further provide strong general-purpose speech representations. Despite these advances, the dominant SV formulation remains discriminative: an utterance is compressed into an identity-optimized embedding.

Such embeddings are effective but provide limited access to the structure underlying verification decisions. Speech jointly carries speaker, linguistic, prosodic, channel, and environmental information~\cite{bai2021speaker,chen2022wavlm}, while SSL models distribute these attributes non-uniformly across their representations~\cite{pasad2021layer,ashihara2024what}. A verification score therefore reveals speaker similarity but little about \emph{what} information is represented or \emph{how} speaker-related evidence evolves over time—two questions that are particularly relevant to interpretable speaker processing.

Factorized speech representations partially address the first question by separating speaker or timbre from linguistic and acoustic factors~\cite{speechsplit2022}. Speaker–content separation has also been explored directly for robust SV using pretrained representations and latent diffusion~\cite{li2025taslp}. However, factor separation alone does not explicitly model how the resulting speaker representation evolves over time.

Predictive representation learning provides a complementary perspective. World models learn compact latent states together with predictive dynamics~\cite{ha2018world,hafner2019learning}, while joint-embedding predictive architectures model unobserved information directly in representation space~\cite{lecun2022path,assran2023self}. Predictive representation learning has recently been extended to audio~\cite{fei2024ajepa,tuncay2025audiojepa,yuksel2025wavjepa}, and speech world models have explored latent dynamics for general speech reasoning~\cite{zhou2025speech_wm}. Yet structured predictive latent-state modeling remains largely unexplored for speaker verification.

We therefore formulate SV through a \emph{structured speaker world model}. Here, \emph{world model} refers to a predictive latent-state model of speech observations and their temporal evolution rather than an action-conditioned model for control. From frozen WavLM features, the model infers speaker-, content-, and environment-oriented states, reconstructs the current observation, and predicts subsequent states. To provide structural supervision beyond speaker labels, we introduce controlled observation pairs in which speaker, linguistic content, or acoustic condition is varied while the remaining factors are held fixed. Rather than assuming semantic or causal disentanglement from the architecture, we explicitly test what information is accessible from each state and whether the learned speaker dynamics provide information beyond a conventional verification embedding.

Our contributions are threefold. First, we formulate SV as structured predictive world modeling with controlled factor variation and perform a complete WavLM-large layer analysis, revealing a $3.3\times$ EER gap between the most speaker-discriminative and final layers. Second, post-hoc speaker, phonetic, and environment probes directly evaluate the resulting state structure: speaker information is nearly exclusively accessible from the speaker state, while content and environment exhibit distinct but partially overlapping selectivity. Controlled-pair regularization reduces LibriSpeech EER from 1.18\% to 0.55\%. Third, we reuse the learned speaker dynamics for zero-shot SCD, where prediction residuals achieve 0.451 F1 on the AMI test set with a 0.5\,s collar, compared with 0.340 for a matched embedding-based signal.

\section{Related Work}
\label{sec:related}

\subsection{Speaker Verification and SSL Representations}

Modern SV has progressed from i-vectors~\cite{dehak2011front} and x-vectors~\cite{snyder2018xvectors} to ECAPA-TDNN~\cite{desplanques2020ecapa}, MFA-Conformer~\cite{zhang2022mfa}, CAM++\cite{wang2023cam}, and ReDimNet2\cite{redimnet2}, typically using discriminative objectives such as AAM-Softmax~\cite{deng2019arcface}. SSL models including CPC~\cite{oord2018representation}, wav2vec 2.0~\cite{baevski2020wav2vec}, HuBERT~\cite{hsu2021hubert}, data2vec~\cite{baevski2022data2vec}, UniSpeech-SAT~\cite{chen2022unispeech}, and WavLM~\cite{chen2022wavlm} provide general speech representations. Since speaker, phonetic, and acoustic information varies substantially across SSL layers~\cite{pasad2021layer,ashihara2024what}, we empirically select the WavLM layer for SV.

\subsection{Factorized Speech Representations}

Speech representations combine multiple generative factors. Prior work explores factorization through latent-variable, information-bottleneck, adversarial, and structured representations~\cite{hsu2017unsupervised,speechsplit2022}, including speaker–content separation for robust SV~\cite{li2025taslp}. In contrast, we model speaker, content, and environment as evolving latent states and evaluate their factor selectivity through independent post-hoc probes.

\subsection{Predictive Modeling and Speaker Dynamics}

Predictive learning models future or unobserved representations through approaches such as CPC~\cite{oord2018representation}, world models~\cite{ha2018world,hafner2019learning}, and joint-embedding prediction~\cite{lecun2022path,assran2023self}, with recent extensions to audio and speech~\cite{fei2024ajepa,tuncay2025audiojepa,yuksel2025wavjepa,zhou2025speech_wm}. Rather than learning a general audio model, we use predictive dynamics to structure speaker representations and detect changes as violations of predicted speaker-state evolution, complementing conventional SCD based on neighboring representations~\cite{park2022review,anidjar2023scd}.

\section{Method}
\label{sec:method}

\begin{figure*}[t]
\centering
\includegraphics[width=0.8\textwidth]{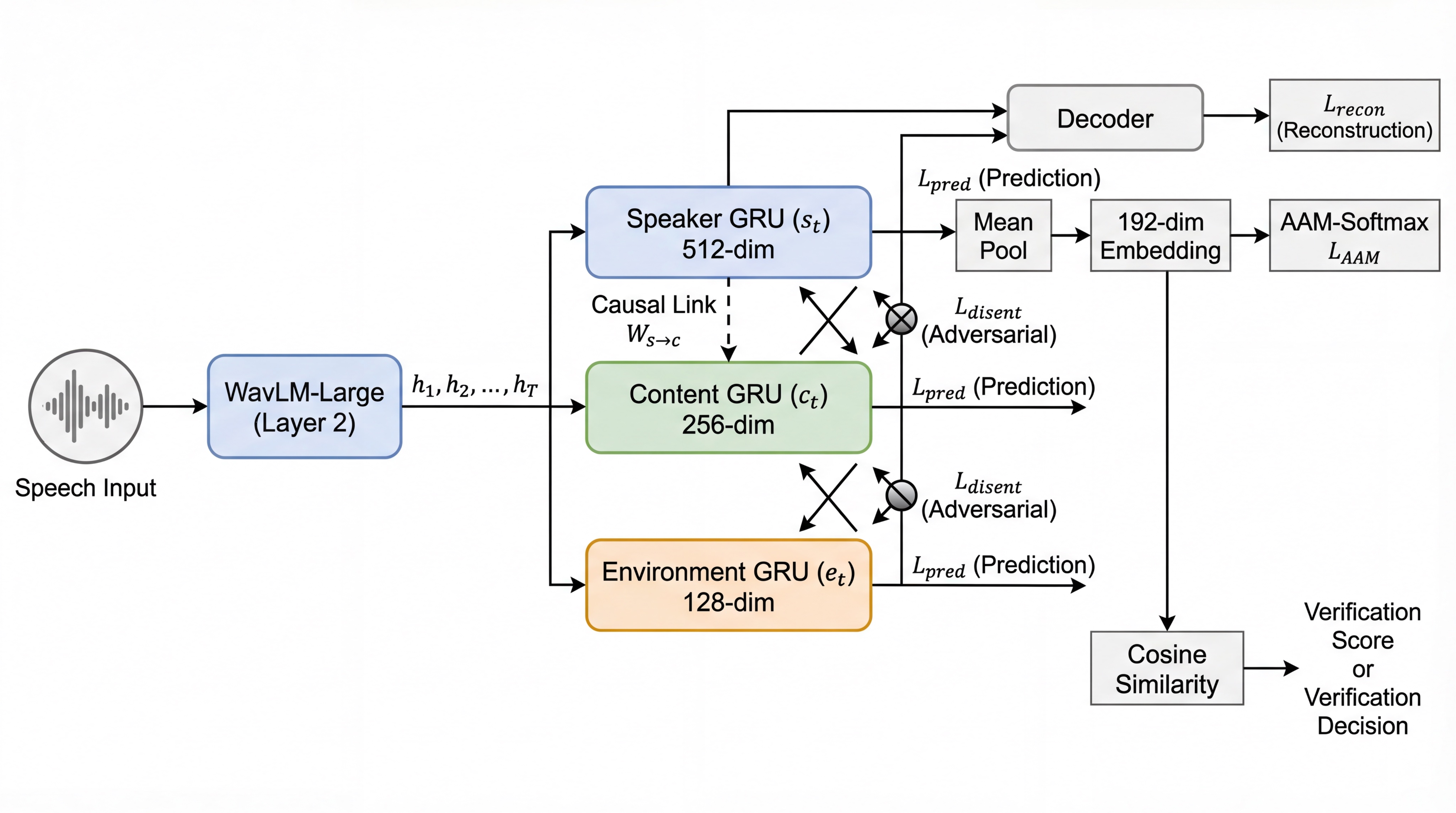}
\caption{Structured speaker world model. Frozen WavLM features are mapped to speaker-, content-, and environment-oriented states with recurrent dynamics. Training combines reconstruction, state prediction, disentanglement, and speaker discrimination. The pooled speaker state forms the SV embedding, while its prediction residual provides a zero-shot SCD signal.}
\label{fig:pipeline}
\end{figure*}

Figure~\ref{fig:pipeline} summarizes the proposed model. Frozen WavLM features are mapped to speaker-, content-, and environment-oriented recurrent states that reconstruct the current observation and predict their one-step evolution. Controlled-pair and adversarial objectives encourage factor selectivity. The pooled speaker state forms the SV embedding, while its prediction residual is reused for SCD.

\subsection{SSL Observation Representation}

Given a frozen SSL encoder, we extract frame-level observations from layer $\ell$,
\begin{equation}
\mathbf H^{(\ell)} =
[\mathbf h^{(\ell)}_1,\ldots,\mathbf h^{(\ell)}_T]
\in\mathbb R^{T\times D}.
\end{equation}
We evaluate each WavLM-large layer using temporal mean pooling and cosine scoring, then use the most speaker-discriminative layer $\ell^*$ for subsequent experiments.

\subsection{Structured Speaker World Model}

Each SSL observation is represented by
\begin{equation}
\mathbf z_t =
[
\mathbf s_t^{spk};
\mathbf s_t^{cnt};
\mathbf s_t^{env}],
\end{equation}
where the components are intended to preferentially encode speaker-, content-, and environment-related information.

Each state performs recurrent inference,
\begin{equation}
\mathbf s_t^k =
\mathrm{GRU}_{k}
(\mathbf h_t,\mathbf s_{t-1}^{k}),
\qquad
k\in\{\mathrm{spk},\mathrm{cnt},\mathrm{env}\}.
\end{equation}

The speaker state represents frame-level speaker-related evidence rather than a fixed identity variable.

We introduce an asymmetric speaker-to-content dependency,
\begin{equation}
\tilde{\mathbf s}_t^{cnt} =
\mathbf s_t^{cnt}
+
\mathbf W_{s\rightarrow c}\mathbf s_t^{spk},
\label{eq:conditioning}
\end{equation}
reflecting the hypothesis that speaker characteristics influence the acoustic realization of linguistic content, without interpreting the connection causally.

The observation model reconstructs the SSL representation,
\begin{equation}
\hat{\mathbf h}_t =
\mathbf W_r
[
\mathbf s_t^{spk};
\tilde{\mathbf s}_t^{cnt};
\mathbf s_t^{env}],
\end{equation}
using
\begin{equation}
\mathcal L_{\mathrm{recon}} =
\frac{1}{T}
\sum_{t=1}^{T}
\|\hat{\mathbf h}_t-\mathbf h_t\|_2^2.
\end{equation}

Each state predicts its subsequent value,
\begin{equation}
\hat{\mathbf s}_{t+1}^{k} =
\mathbf W_p^k\mathbf s_t^k,
\end{equation}
with
\begin{equation}
\mathcal L_{\mathrm{pred}} =
\frac{1}{T-1}
\sum_{t=1}^{T-1}
\sum_{k}
\|\hat{\mathbf s}_{t+1}^{k} -
\mathbf s_{t+1}^{k}\|_2^2.
\end{equation}

Reconstruction preserves information needed to explain the SSL observation, while prediction encourages locally predictable latent dynamics.

\subsection{Controlled-Pair Disentanglement}
\label{sec:pair}

Speaker supervision alone does not determine how non-speaker information should be distributed across auxiliary states. We therefore introduce controlled-pair regularization inspired by paired-observation factor disentanglement~\cite{liu2021relighting}. The three pair types are
\begin{align}
\mathcal P_{spk}:&
\quad spk_i\neq spk_j,\; cnt_i=cnt_j,\; env_i=env_j,\\
\mathcal P_{cnt}:&
\quad spk_i=spk_j,\; cnt_i\neq cnt_j,\; env_i=env_j,\\
\mathcal P_{env}:&
\quad spk_i=spk_j,\; cnt_i=cnt_j,\; env_i\neq env_j.
\end{align}

For a pair in $\mathcal P_k$, only factor $k$ varies, so states associated with unchanged factors are constrained to remain similar:
\begin{equation}
\mathcal L_{\mathrm{pair}}^{(k)} =
\sum_{q\neq k}
d(
\bar{\mathbf s}_i^q,
\bar{\mathbf s}_j^q),
\end{equation}
where
\begin{equation}
\bar{\mathbf s}^{q} =
\mathrm{Mean}_t(\mathbf s_t^{q})
\end{equation}
and $d(\cdot,\cdot)$ is the state distance used in our implementation.

The complete pair objective is
\begin{equation}
\mathcal L_{\mathrm{pair}} =
\sum_{k\in\{\mathrm{spk},\mathrm{cnt},\mathrm{env}\}}
\mathcal L_{\mathrm{pair}}^{(k)}.
\label{eq:pair}
\end{equation}

We impose invariance only on unchanged factors rather than forcing the varying state apart with a fixed margin.

LibriSpeech does not contain the required factorial combinations, so we additionally use a private controlled-recording corpus following the controlled spatial and acoustic recording principles of~\cite{liu2025mmw}. Repeated speaker, content, and acoustic-condition combinations enable the three pair types above.

Speaker leakage from auxiliary states is further suppressed using a speaker classifier connected through a gradient-reversal layer (GRL)~\cite{ganin2016domain}. Denoting this adversarial loss by $\mathcal L_{\mathrm{GRL}}$,
\begin{equation}
\mathcal L_{\mathrm{disent}} =
\mathcal L_{\mathrm{GRL}}
+
\lambda_{\mathrm{pair}}
\mathcal L_{\mathrm{pair}}.
\end{equation}

Phonetic and environment labels used in post-hoc probes are not training targets of the world model.

\subsection{Speaker Verification Objective}

The verification embedding is
\begin{equation}
\mathbf e =
\mathbf W_e
\mathrm{Mean}_t(\mathbf s_t^{spk}),
\end{equation}
and is optimized using AAM-Softmax, denoted by $\mathcal L_{\mathrm{AAM}}$.

The complete objective is
\begin{equation}
\mathcal L =
\mathcal L_{\mathrm{recon}}
+
\lambda_p\mathcal L_{\mathrm{pred}}
+
\lambda_d\mathcal L_{\mathrm{disent}}
+
\lambda_s\mathcal L_{\mathrm{AAM}}.
\label{eq:objective}
\end{equation}

\subsection{World-Model Dynamics for Speaker Change Detection}

The learned speaker dynamics are reused without SCD-specific training. We define
\begin{equation}
r_t =
\left\|
\mathbf s_t^{spk} -
\hat{\mathbf s}_t^{spk}
\right\|_2 =
\left\|
\mathbf s_t^{spk} -
\mathbf W_p^{spk}\mathbf s_{t-1}^{spk}
\right\|_2.
\label{eq:scd}
\end{equation}

After temporal smoothing, changes are detected by thresholding $r_t$, with the threshold selected on development data.

\section{Experiments}
\label{sec:experiments}

\subsection{Setup}

We train on LibriSpeech train-clean-100 (251 speakers, 100\,h). WavLM-large is frozen and only the approximately 640K-parameter world-model head is optimized. Controlled pairs additionally use the private corpus described in Sec.~\ref{sec:pair}; this corpus is used only for structural supervision.

SV is evaluated by equal error rate (EER). For SCD, the trained model is evaluated zero-shot on the AMI test set. All compared signals use identical analysis windows, smoothing, development-set threshold selection, overlap handling, and a 0.5\,s collar.

\subsection{RQ1: Where Is Speaker Information in SSL?}

\begin{figure}[t]
\centering
\includegraphics[width=\columnwidth]{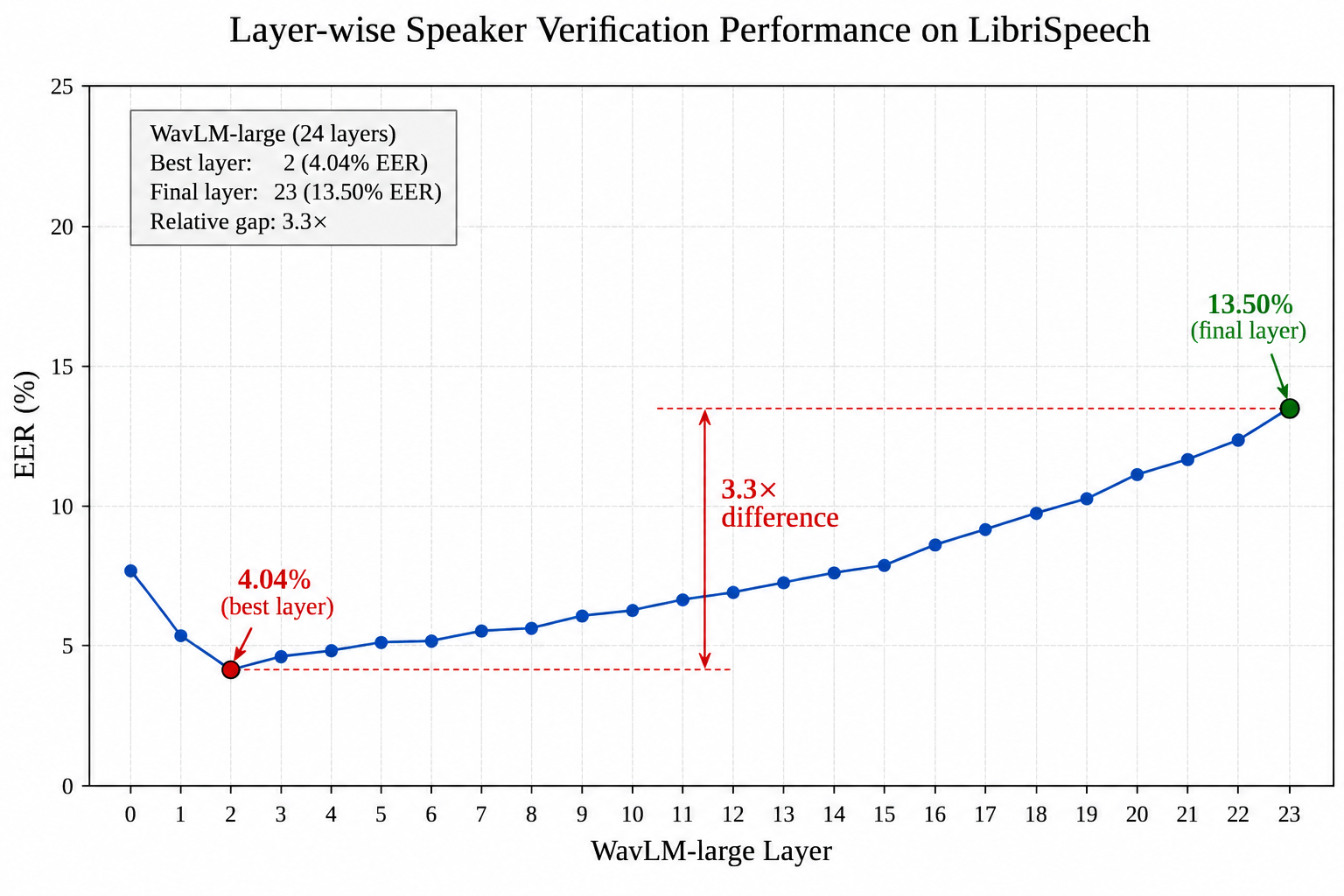}
\caption{Layer-wise SV EER (\%) of frozen WavLM-large on LibriSpeech. Layer~2 is used in subsequent experiments.}
\label{fig:layer_sweep}
\end{figure}

Figure~\ref{fig:layer_sweep} evaluates every WavLM-large transformer layer using temporal mean pooling and cosine scoring. Layer~2 achieves the lowest EER of 4.04\%, while the final layer reaches 13.50\%, a $3.3\times$ difference. We therefore use layer~2 in subsequent experiments.

\subsection{RQ2: What Do the Learned States Represent?}
\label{sec:state_analysis}

After training, the world model is frozen and identical lightweight probes are independently trained on each state for speaker identity, frame-level phonetic content, and environment.

\begin{table}[t]
\centering
\caption{Factor probing accuracy (\%) on frozen world states.}
\label{tab:probe}
\small
\setlength{\tabcolsep}{4.7pt}
\begin{tabular}{@{}lccc@{}}
\toprule
State & Speaker & Phone & Environment\\
\midrule
$\mathbf s^{spk}$
& \textbf{99.9}
& 0.01
& 0.0\\
$\mathbf s^{cnt}$
& 0.5
& \textbf{90.4}
& 58.5\\
$\mathbf s^{env}$
& 0.0
& 36.7
& \textbf{79.2}\\
\bottomrule
\end{tabular}
\end{table}

Table~\ref{tab:probe} shows strong speaker selectivity: $\mathbf s^{spk}$ achieves 99.9\% speaker accuracy with almost no probe-accessible phonetic or environment information, while speaker identity is nearly inaccessible from the auxiliary states. Content and environment are less completely separated: $\mathbf s^{cnt}$ gives the highest phone accuracy (90.4\%), and $\mathbf s^{env}$ gives the highest environment accuracy (79.2\%), but cross-factor information remains. We therefore describe the states as factor-selective rather than fully disentangled.

\subsection{RQ3: What Contributes to Verification Performance?}

Table~\ref{tab:ablation} compares the full model with controlled alternatives.

\begin{table}[t]
\centering
\caption{Controlled ablation on LibriSpeech. EER is reported in \%.}
\label{tab:ablation}
\small
\setlength{\tabcolsep}{4.2pt}
\begin{tabular}{@{}lc@{}}
\toprule
Method & EER $\downarrow$\\
\midrule
WavLM L2 + cosine
& 4.04\\
Single GRU + AAM
& 1.29\\
Three-stream + AAM
& 1.15\\
World model w/o $\mathrm{spk}\rightarrow\mathrm{cnt}$
& 1.21\\
World model w/o $\mathcal L_{\mathrm{pred}}$
& 1.17\\
World model w/o $\mathcal L_{\mathrm{pair}}$
& 1.18\\
World model w/o $\mathcal L_{\mathrm{GRL}}$
& 1.19\\
\textbf{World model}
& \textbf{0.55}\\
\bottomrule
\end{tabular}
\end{table}

The complete model achieves 0.55\% EER. Removing controlled-pair regularization increases EER to 1.18\%, corresponding to a 53.4\% relative reduction when $\mathcal L_{\mathrm{pair}}$ is restored. The single-GRU (1.29\%) and three-stream (1.15\%) baselines further show that the gain is not explained solely by supervised recurrence or multiple latent streams.

\subsection{RQ4: Do Predictive Speaker Dynamics Transfer to Change Detection?}

We compare the prediction residual in Eq.~\ref{eq:scd} with cosine distance between adjacent sliding-window SV embeddings and direct distance between adjacent speaker states.

\begin{table}[t]
\centering
\caption{Zero-shot SCD F1 on the AMI test set using a 0.5\,s collar.}
\label{tab:scd}
\small
\setlength{\tabcolsep}{7pt}
\begin{tabular}{@{}lc@{}}
\toprule
Signal & F1 $\uparrow$\\
\midrule
Embedding cosine
& 0.340\\
Speaker-state distance
& 0.365\\
Prediction residual
& \textbf{0.451}\\
\bottomrule
\end{tabular}
\end{table}

The prediction residual achieves 0.451 F1 without SCD-specific training, versus 0.340 for embedding cosine and 0.365 for direct speaker-state distance, corresponding to relative improvements of 32.6\% and 23.6\%. Since all signals use identical post-processing, the result suggests that explicit speaker-state prediction provides a useful change cue beyond static representation discontinuity.

The results jointly support factor-selective state organization and reusable speaker dynamics. Speaker information is highly concentrated in $\mathbf s^{spk}$, controlled-pair regularization substantially improves SV, and prediction residuals outperform matched static signals for zero-shot SCD.

These results do not establish causal identification or statistical independence. The speaker-to-content connection remains an architectural prior, near-zero probe accuracy does not imply zero mutual information, and the reported 640K parameters refer only to the trainable head on frozen WavLM-large.

\section{Conclusion}
\label{sec:conclusion}

We formulated speaker verification as structured predictive modeling of speaker-, content-, and environment-oriented latent states. Controlled observation pairs provide structural supervision by varying one factor while holding the others fixed. Post-hoc probes show particularly strong speaker selectivity, while content and environment remain partially coupled. The full model achieves 0.55\% EER on LibriSpeech versus 1.18\% without controlled-pair regularization. Its speaker-state prediction residual further transfers to zero-shot SCD, achieving 0.451 F1 on AMI versus 0.340 for a matched embedding-based signal. Structured predictive modeling can therefore improve speaker discrimination while exposing interpretable latent organization and reusable temporal dynamics.

\bibliographystyle{IEEEtran}
\bibliography{refs}

\end{document}